\documentclass{amsart}
\numberwithin{equation}{section}
\usepackage{epsfig}
\usepackage{subcaption}
\usepackage{calc}
\usepackage{amssymb}
\usepackage{amstext}
\usepackage{amsmath}
\usepackage{amsthm}
\usepackage{multicol}
\usepackage{pslatex}
\usepackage{apalike}
\usepackage{hyperref}
\usepackage{enumitem}
\usepackage[bottom]{footmisc}
\usepackage{xcolor}
\usepackage{xspace}
\usepackage{lmodern}
\usepackage[T1]{fontenc}
\usepackage{textcomp}
\usepackage{url}
\usepackage{etoolbox}
\newcommand{\xn}{\noindent}

\newcommand{\dt}{\Delta t}

\newcommand{\xv}{\vspace{0.2cm}}
\newcommand{\fmode}{\texttt{Free} mode\xspace}
\newcommand{\cmode}{\texttt{Classical} mode\xspace}
\newcommand{\onedeg}{$1^{\circ}$\xspace}
\newcommand{\ninetydeg}{$90^\circ$\xspace}
\newcommand{\vn}[1]{\texttt{#1}}          
\newcommand{\abase}{\vn{a\_base}}
\newcommand{\arod}{\vn{a\_rod\_on\_bob}}
\newcommand{\acrank}{\vn{a\_pivot\_crank}}
\newcommand{\mbob}{\vn{mass\_bob}\xspace}

\renewcommand{\labelenumi}{\arabic{enumi}.}

\begin{document}

\title{A note on the Kapitza Pendulum: \\ Computational Analysis Incorporating the Dynamics of the Pendulum's Supporting Base}

\author{Assaf Marron}
\address{Dept. of Computer Science and Applied Mathematics, Weizmann Institute of Science, Rehovot, 76100, Israel}
\email{assaf.marron@weizmann.ac.il}
\author{Smadar Szekely}
\address{Dept. of Computer Science and Applied Mathematics, Weizmann Institute of Science, Rehovot, 76100, Israel}
\email{smadar.szekely@weizmann.ac.il}
\author{Irun R. Cohen}
\address{Dept. of Immunology and Regenerative Biology, Weizmann Institute of Science, Rehovot, 76100, Israel}
\email{irun.cohen@weizmann.ac.il}
\author{David Harel}
\address{Dept. of Computer Science and Applied Mathematics, Weizmann Institute of Science, Rehovot, 76100, Israel}
\email{david.harel@weizmann.ac.il}

\begin{abstract} 
The Kapitza Pendulum effect, in which the fall of an inverted pendulum is prevented solely due to forceful vibration of the pendulum's pivot point, has been described in the literature as surprising, curious, and counterintuitive.
By considering the base supporting the apparatus alongside the pendulum itself, we offer a view of this remarkable phenomenon as a natural part of the overall dynamics. 
Specifically, we present a discrete-time computational model and simulation runs in which the base mass is a parameter.
To represent the base’s reaction to forces applied to it, and to free it from the effects of Earth's gravity,  we eliminate gravity from the model altogether and replace the gravitational force on the bob with an externally prescribed downward force of equal magnitude and direction. 
While we defer a systematic characterization of how model parameters affect the observed behavior, our simulations show that, 
for a fixed bob mass, the smaller the mass of the base, the higher the oscillation frequencies required to maintain the pendulum's angle from the vertical  below \ninetydeg. 
\\ Furthermore, varying masses and frequencies, we observe other behaviors, including sustained wide angular swings that do not cross the vertical, and significant displacement of the entire device.  \\ 
More generally, the interactions between the vibrating pendulum and its environment illustrate how the continuous or periodic effects of forces, conditions and  inertia in a system can contribute to order in a subsystem, reminiscent of the principle discussed by Schr\"odinger in his book \emph{``What Is Life?''},  expressed in the heading \emph{``Organization Maintained by Extracting ‘Order’ from the Environment''}.

\end{abstract}
\maketitle

\section{Introduction}\label{sec:introduction}

The dynamics of the \emph{Kapitza Pendulum Effect} (KPE),   
in which an inverted pendulum whose pivot point vibrates violently maintains an upright position and resists gravity, 
has been described and analyzed in \cite{stephenson1908pendulum,kapitza1965pendulum,levi2019geometrical,levi1998geometryKapitza,artstein2021KapitzaRevisited}, among others. 
Here we examine how the structure holding the entire apparatus in place, whose existence is reflected in the classical models' assumption of a fixed pivot path,  affects the pendulum's behavior. 

More specifically, we show numerically that the mass of the base of the apparatus (which may or may not be coupled with planet Earth) influences the behavior of the Kapitza Pendulum (KP), including changes to the frequency at which the pendulum can be sustained in angle less than \ninetydeg from the vertical. 

In Section~\ref{sec:model} we describe our model as well as rationale for various assumptions underlying our computation and simulation.
In Section~\ref{sec:validating} we discuss the steps we took to validate the model and its software implementation.
In Section~\ref{sec:results} we show our main results. We focus here on showing that the mass of the base affects the KP behavior, and defer to future research detailed formulation of relationship patterns between various parameters and resulting behavior.  

This note is motivated by our broader interest in system engineering, and specifically in  emergent phenomena in complex artificial and natural systems. We conjecture that the sustainment of system states that may be described as counter-intuitive, peculiar, curious or surprising \footnote{See, for example, references to KPE using these four adjectives (counter-intuitive, peculiar, curious and surprising) in~\cite{artstein2021KapitzaRevisited,levi1998geometryKapitza},~\cite{kapitza1965pendulum},~\cite{butikov2011criterion}, and~\cite{dalessio2013manyBodySurprising}, respectively.}
is caused in part by persistent properties of the system's environment, and that incorporating such aspects of the environment in system models may provide useful insights. 
We turned to studying specifically the KPE as a compact and clear illustration of this more general conjecture following a chance meeting with Zvi Artstein when he was researching an analytical explanation of the intriguing phenomenon of KPE~\cite{artstein2021KapitzaRevisited}. 

The supplemental material, available online at{\small~\url{https://anonymous.4open.science/r/Kapitza-Supp-Material-60BD/}}, includes the program source code used in our numerical simulations, instructions for installing and running the software with various settings, and a folder with the full results of the simulation runs reported here. 
\section{A KP Model Incorporating the Oscillator and Base}\label{sec:model}

Below we describe in more detail the model's entities, parameters, measured quantities and method of computation. 
The full details are available in the supplemental material. 

\subsection{The classical model.}\label{sec:classical}  
\begin{figure}[t] 
  \hrule
  \xv 
    \noindent\hspace*{-2cm}
  	\includegraphics[scale=0.5,trim={0 0  0 0},clip]{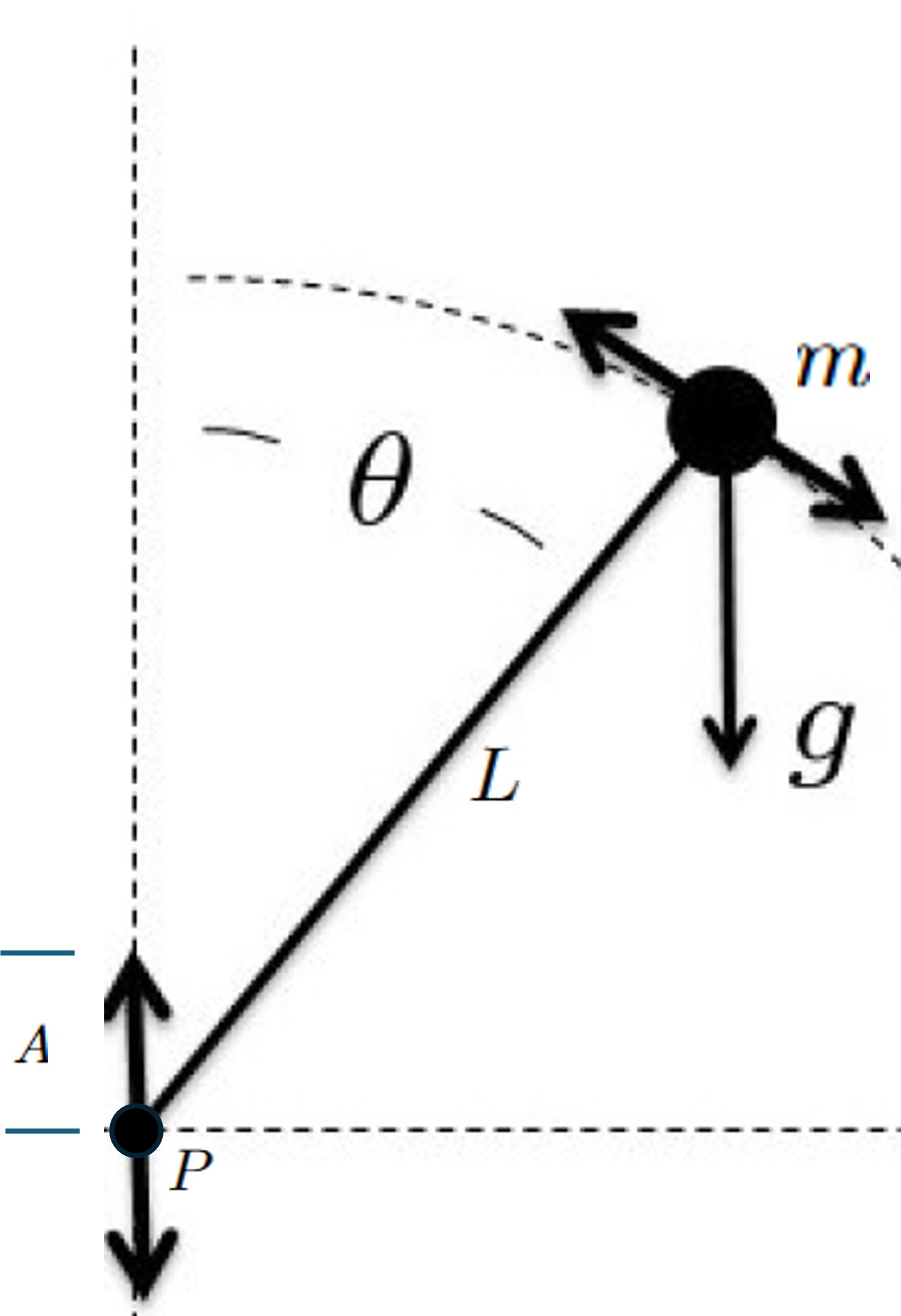}
     \captionsetup{width=\textwidth}
	\caption{Kapitza pendulum -- classical model~\cite{artstein2021KapitzaRevisited}. A rigid straight rod of length $L$ is connected at one end to a bob with mass $m$, and, at the other end, to a pivot point $P$ around which the rod can freely rotate. The pivot oscillates vertically with an amplitude $A$. When the rod is set initially at a near-upright position and the oscillation frequency is above a certain threshold, the rod remains close to vertical and the angle $\theta$ of the rod as measured from the vertical clockwise satisfies~$\theta<<$~\ninetydeg.}   
    \xv 
  \hrule
	\label{fig:kpclassical}	
\end{figure}

\begin{figure}[ht] 
  \hrule
  \xv 
    \noindent\hspace*{-2cm}
  	\includegraphics[scale=0.7,trim={0 500  0 0},clip]{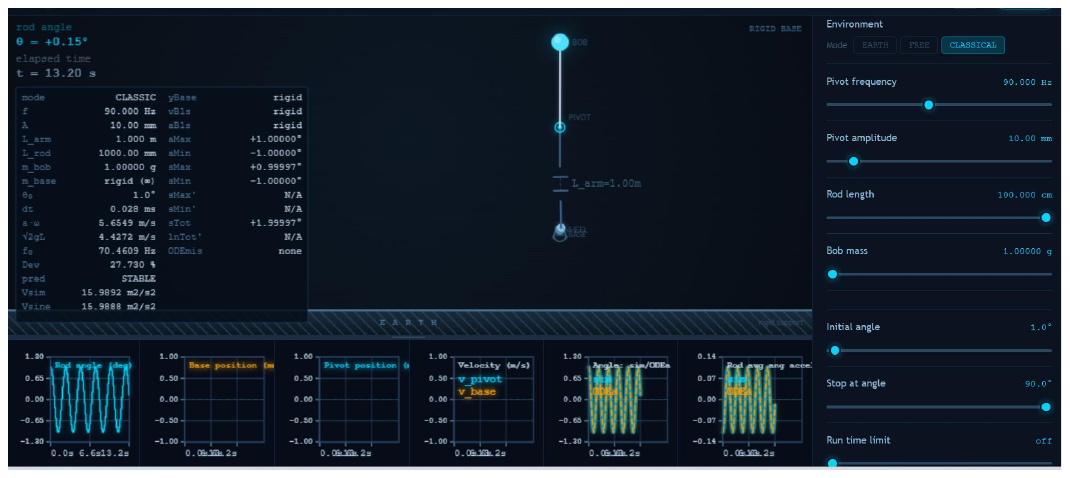}
     \captionsetup{width=\textwidth}
	\caption{Kapitza pendulum simulation and analysis tool - screen image example.
    The application animates the pendulum motions, draws graphs of the behavior, displays measured numerical information about the run. The sliders on the right set the run parameters. The graph on the bottom left shows the rod angle, and illustrates the slow fluctuation of the angle between \onedeg  and -\onedeg; the line itself is wavy (may simply appear thick) due to the pivot's vibrations. The graphs with dashed yellow lines superimposed on blue lines show the comparison of certain measurements to analytical ODE results.  \\ Not shown are the controls for starting and stopping the run,  additional parameter  settings, additional measured properties, and more detailed graphs. 
    To see the full animation and execution results, the application can be run using the supplemental materials. Details of the measured quantities are provided in Section~\ref{sec:qauntities}.
    }   
    \xv 
  \hrule
	\label{fig:oneRun}
\end{figure}

Figure~\ref{fig:kpclassical} depicts the classical KP setting as introduced by Stephenson\cite{stephenson1908pendulum} and later by Kapitza~\cite{kapitza1965pendulum} (also spelled Kapitsa). 
A rigid straight rod of length $L$ is connected at one end to a bob with mass $m$, and, at the other end, to a pivot point $P$ around which the rod can freely rotate. The pivot oscillates vertically at a frequency $f$ with an amplitude $A$. 
As stated in the introduction, KPE refers to the observation  that when the rod is set initially at a near-upright position and the oscillation frequency $f$ of $P$ is above a certain threshold $f_0$, the rod remains close to vertical and the angle $\theta$ of the rod as measured from the vertical clockwise, fluctuates around zero at a frequency $f_\theta$ much lower than $f$. See Figure~\ref{fig:oneRun} for graphs depicting the phenomenon properties over time.


Key assumptions that are commonly stated in modeling the KPE include:
\begin{enumerate}
    \item While the physical setting is naturally three dimensional and some studies do consider three-dimensional movement, classical models treat the entire apparatus as two dimensional.  
    \item The location of the path of the oscillating pivot is fixed;  that is, $P$ always travels the constant amplitude $A$ below and above a fixed point. 
    \item The rod is a straight line and its mass is negligible.
    \item The stabilizing oscillation frequency far exceeds the natural frequency of the pendulum as dictated by $L$ when the bob is hanging down.
    \item There is no air resistance or friction.
\end{enumerate}

An additional assumption that remains tacit but may not be trivial is that the delay of force transmission in the pendulum's rod is negligible. 

By and large, studies of the phenomenon, including
~\cite{kapitza1965pendulum,levi2019geometrical,levi1998geometryKapitza,artstein2021KapitzaRevisited}, are analytical,   providing equations for the time-dependent, yet fully periodic forces, motions and paths. 

A key result~\cite{kapitza1965pendulum} is that the pendulum will remain near vertical if the vibration frequency $f$ satisfies: 

\begin{equation}
f
>
\frac{\sqrt{2gL}}{2\pi A}.
\label{eq:fStable}
\end{equation}


We refer to the expression on the right hand side as the analytical threshold frequency. 

\subsection{Extending the model.}\label{subsec:extendModel}
\begin{figure}[t] 

  	\includegraphics[scale=0.7,trim={0 -15  0 0},clip]{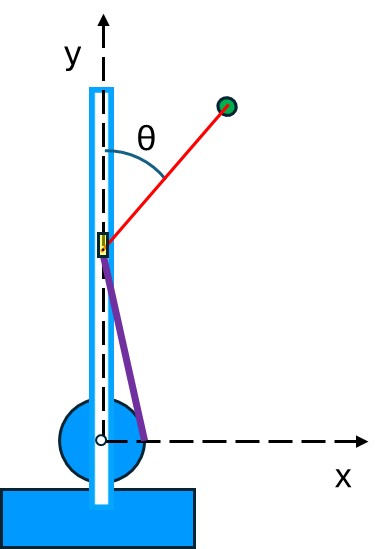}
    \captionsetup{width=\textwidth}
	\caption{Kapitza pendulum - extended model. The pendulum rod (red) connects the bob (green circle) and the pivot point. The pivot point is anchored in a slide (yellow rectangle) that travels vertically along a guiding track (blue). The movement of the pivot is controlled by an oscillator comprised of  crank wheel (blue) and crank arm (purple). The oscillator and the guiding track are mounted rigidly on a base (blue rectangle) their mass is considered part of the base mass. The initial location of the center of the crank wheel is at (0,0) in the reference cartesian system. Initially, the crank arm is vertical is above the wheel's center; it is shown here a quarter of turn from that position.   
    }   
    \xv 
  \hrule
	\label{fig:kpextended}
\end{figure}

The second assumption listed above is that the pivot oscillates vertically around a point that is fixed in space. The method for ensuring this assumption is not part of the standard computational models and mathematical analyses. A typical mechanical solution is attaching the device to a solid and heavy base, which in turn, naturally is also  coupled to planet Earth. Focusing on this issue we extend the model as follows: 
\begin{enumerate}
   \item{The model includes the mechanism driving the pivot's oscillations. We chose a wheel-and-crank device (see Figure~\ref{fig:kpextended}) as it provides a readily computed, near-sinusoidal pivot motion, as compared, say, with mechanisms based on a cam-and-spring or switching electromagnets. Specifically:} 
\begin{itemize}
    \item{We assume the wheel's mass and motor power supply are such that the wheel's angular velocity is constant and is unperturbed by the resistance of the pivot.} 
    \item{The wheel's radius dictates the amplitude $A$ of the pivot's oscillation.} 
    \item{The pivot can only move vertically, e.g.,  as when moving inside a guiding and constraining frictionless track (\emph{the pivot's track} hereafter) similar to the constrained motion of a piston in a fixed cylinder.
    \item While the geometry of the drive is used for precise pivot location, we assume that length of the crank arm is large enough compared with $A$ so that the reactive force that the pivot's acceleration applies to the crank and wheel can be considered to always have a vertical direction.} 
\end{itemize} 
    
   \item{The model includes a base, with mass \verb|mass_base|, upon which the driving device is mounted. We assume that the two are coupled rigidly to each other.}   
   \item{The pivot is attached only to the crank arm. The track constraining the pivot's horizontal movement is attached only to the above base.}
   \item{We separate Earth's roles as (i) inducer of a downward force on the bob, and (ii) when coupled to the base, increasing the effective inertial mass of the base:}  
    \begin{itemize} 
    \item{The simulation has two modes: (i) \verb|Classical| mode, which mimics the standard analytical model, in which the pivot's path remains fixed in space without specifying base properties, and (ii) \fmode , in which the base can move vertically. We retain the assumption from the classical model that the pivot cannot move horizontally. In future research this assumption can be relaxed by incorporating the mechanism preventing horizontal movement. In \fmode, we simulate the KP behavior away from any external gravitational source; a downward force is applied to the bob (and only to the bob) by an external source without an inertial or gravitational mass, such as an electrostatic force -- as by having a negative charge at the bob, and a positive one far below the base. We assume that this downward force remains constant at $mg$ regardless of the motions and displacement; the only forces applied to the base are those applied by the pendulum.}
    \end{itemize}
\item{We assume that the speed of force transmission in the rod, which is the same as the speed of sound in the rod's medium, is high enough to not affect the results.} 
\end{enumerate} 

We defer to future research a version of the model with a third mode, termed \verb|Earth|, in which the base is coupled to planet Earth by a spring whose spring constant and damping are parameters of the simulation. 

\subsection{The concept of stability.} 

While the concept of stability is an important motivation for the present work, particularly when such stability is surprising or constantly tested, we do not use the term in discussing our results. Instead, we focus on comparing measurable quantities, such as angles, ranges of angular motions (i.e., swing spans),  displacements, velocities, accelerations, and the durations for which certain properties are observed. 

\subsection{Simulation parameters and Measured Quantities.}\label{sec:qauntities}

Below are the main quantities associated with the simulation including parameters that are input to each run, the measured quantities, i.e., observed results, of each such run, and additional information computed from the above. 
Select values appear in the tables in this paper; the full list of actual values associated with each reported run appear in a file in the supplemental material.
 
\xv 
\xn\textbf{Run parameters:} \\ (Variable names are followed by common math notations of these magnitudes): 

\begin{enumerate}
\item{\verb|Mode:| \cmode or \fmode, as explained in Section~\ref{subsec:extendModel}.}
\item{\verb|frequency_pivot_hz| ($f$): Set pivot vibration frequency, which is also the revolutions per second (Hz) of the crank wheel. Modified in 0.01Hz increments.} 
\item{\verb|amplitude_pivot_m| ($A$): Amplitude of pivot, in meters; a full cycle contains 4 amplitudes.} 
\item{\verb|L_rod_m| ($L$): Length of rod in meters.}
\item{\verb|mass_bob_kg|:  Mass of the pendulum's bob. In Kilograms.} 
\item{\verb|mass_base_kg|: Mass of the base holding the pendulum including the oscillator, the pivot's confining track, and the platform upon which the oscillator is mounted. In Kg.} 
\item{\verb|angle_rod_initial_deg| ($\theta_0$): Initial angle of the rod relative to the vertical, clockwise. In degrees.} 
\item{\verb|stop_angle_deg|: Stop the run when the pendulum reaches this angle; In degrees; usually set at \ninetydeg.}  
\end{enumerate} 

\xv 
\xn \textbf{Run and visualization control parameters:} 
\begin{enumerate}
\item{\verb|steps_per_amplitude|: The number of discrete simulation steps to be taken when the pivot traverses one amplitude. The discretization time step $dt$ is computed from this value and the oscillation frequency. 
\item{\verb|time_limit_s|:} Optional pre-set time limit for stopping the run. Note that we do not make formal claims as to eventual pendulum behavior if the simulation is continued indefinitely.} 
\item {Additional parameters control run-time validation and retentions and display of history and trajectory information.} 
\end{enumerate}

\xv 

\xn\textbf{Simulation Results Metrics:} (The units of the various quantities in the results files appear in the variable names, such as "\verb|_mm|" for millimeters; in some table entries different units were used for clarity; in the paper units are always displayed explicitly.)

\begin{enumerate} 

\item{\verb|t_stop_s|: Duration of completed run, in seconds.} 

\item{\verb|final_angle_deg| ($\theta$): Angle of the pendulum when the run stopped.}

\item{\verb|y_base_mm|: The vertical displacement of the base from its initial location, in millimeters (the possibility of base movement is a key observation in the extended model of the KP)}

\item{\verb|v_base_1s_mm_s| and \verb|a_base_1s_m_s2|: Average vertical velocity and acceleration of the base over the last second, smoothing out vibrational effects; the variables in the results files are in  millimeters per second and millimeters per seconds squared, although the tables in the paper show these values in meters, meters per second, and meters per second squared} 


\item{Properties of the right-left-right-left swings of the pendulum, including minimum and maximum angles in each swing, the rate of change in the span of such swings (only for swings that cross the vertical), etc.}
\item{The peak and mean square absolute speeds of the pivot -- values used in the analytical calculations.}

\end{enumerate}

\xv 

\xn\textbf{Computed information:}

\begin{enumerate}
\item{\verb|stab_threshold_freq_hz|: The threshold frequency as computed analytically; in Hz.}
\item{\verb|deviation_pct|: percent by which the current frequency differs from the  analytically computed threshold frequency -- useful when the frequency set for the simulation happens to be the threshold frequency for the configuration, i.e., the lowest  (in increments of 0.01 Hz) for which the pendulum does not reach \ninetydeg in less than 120 seconds.} 
\item{\verb|v_hat_sine_ref_m2_s2|:  Mean squared pivot velocity, an ideal sinusoidal oscillation for the simulation frequency, for comparison with actual speeds above.} 
  
\end{enumerate}

\subsection{The discrete-time computations.}  
After setting the initial state, and a special handling of the bob's velocity in the first step, each simulation step carries out the computations listed below. 
The description is simplified; 
the source code provides the full details, including whether each computed quantity refers to the beginning or end of a time step, or is an average over an interval. Such choices can affect the alignment of the computation with the idealized model as well the accumulation of error over time. One choice had a major effect in our setting: the base acceleration and the force transmitted to the bob by the rod depend on each other and are solved for together in the same step. Applying the rod force to the base with a delay of one time step produced spurious numerical effects when the base was light. 
Our validation of the adequacy of the computation, for our purpose is described in Section~\ref{sec:validating}. We defer to future research more detailed validation of specific trajectories and patterns therein.

At the beginning, at $t=0$, only initial values are set. Simulation steps are counted  $k=1,2,3,...$. At the end of simulation step $k$, the time is $\dt \cdot k$ (in the code, $\dt$ appears as \texttt{dt}). After step $k$, at time $t=\dt \cdot k$, the values refer to different times: some for "now", and some for half a step or a full step behind. Each simulation step is computed as follows:

\begin{enumerate}

 \item{Compute the pivot's height above the base at the end of step $k$, from the wheel, crank arm, and pivot geometry. (The base's own new position is not yet known; it is added in item \ref{itm:baseVelAndPos}.\label{itm:pHeightAboveBase}}
 
 \item{Compute the oscillator's contribution to the pivot's acceleration, at time $t=\dt \cdot (k-1)$, from the pivot's heights above the base at times $\dt \cdot (k-2)$, $\dt \cdot (k-1)$ and $dt \cdot k$. This equals the change between the
 average pivot velocities relative to the base over steps $k-1$ and $k$, divided by $\dt$.\label{itm:pivacc}}
 
 \item{Compute the bob's tangential speed at time $t=\dt \cdot (k-1)$ as follows: 
  (a) subtract the pivot's vertical velocity from the bob's vertical velocity (both of step~$k-1$, items~\ref{itm:bobVel} and~\ref{itm:pivotVel});
 (b) take the bob's horizontal velocity of step $k-1$ (item \ref{itm:bobVel})  as is, since the pivot has no horizontal motion; (c) project (a) and (b) onto the direction perpendicular to the rod, using the rod angle at time $t=\dt \cdot (k-1)$, and add the two projections. \label{itm:bobtanspeed}}

 \item{Compute two of the three parts of the rod's contribution to the bob's acceleration (which acts along the rod): (a) the cancellation of gravity's component along the rod, and (b) the centripetal acceleration that keeps the bob on its circle (from the tangential speed of item~\ref{itm:bobtanspeed}).
The third part, the along-the-rod component of the pivot's acceleration, needs the base's acceleration and is completed in item~\ref{itm:twoEquations}.\label{itm:abRodContrib}}

 \item{The base is pushed by the vertical part of the rod's force on the pivot, which is equal and opposite to the rod's force on the bob (\mbob times the rod's contribution to the bob's acceleration). 
 Since the base's acceleration is part of the pivot's acceleration, and so of that contribution, compute the base's acceleration by solving a pair of linear equations: \\
{$$\hspace{1.4cm}\arod = (\acrank + \abase + g)\cdot \cos \theta 
        - \frac{\vn{v\_tan}^2}{\vn{L\_rod}}$$}  and 
$$\hspace{1.6cm} \vn{mass\_base}\cdot\abase = -\,\vn{mass\_bob}\cdot\arod\cdot\cos \theta$$ 
 Then the pivot's acceleration $=$ the oscillator's contribution relative to the base (item~\ref{itm:pivacc}) plus the base's acceleration, and the rod's contribution equals the component along the rod of the pivot's acceleration 
  plus the two parts of item~\ref{itm:abRodContrib}. \\ 
 The base's acceleration, the pivot's acceleration and the rod's contribution refer to
 time $t=\dt \cdot (k-1)$. They use the rod angle at that time and the tangential speed of item~\ref{itm:bobtanspeed}. \label{itm:twoEquations}}
 
 \item{From the rod's contribution to the bob's acceleration (along the rod) and the bob's gravitational acceleration get the bob's horizontal and vertical acceleration.\label{itm:bobAcc}}
 
 \item{The new base velocity equals the previous base velocity plus the base acceleration times $\dt$; \\ 
 The new base position equals the previous base position plus the new base velocity times $\dt$. \\ 
 The pivot's absolute vertical position at the end of step $k$ equals its height above the base (item~\ref{itm:pHeightAboveBase}) plus the new base position. \label{itm:baseVelAndPos}}
 
 \item{The pivot velocity associated with step $k$ equals the difference of the pivot's absolute vertical position at end of step $k$ and 
 its absolute vertical position at end of step $k-1$ divided by $\dt$. This is also an estimate of the instantaneous pivot velocity at
time $t=\dt \cdot k - \dt/2$. It is used in item~\ref{itm:bobtanspeed} of simulation step $k+1$.
 \label{itm:pivotVel}}
 
 \item{Predict the bob's new hypothetical position in space from its total acceleration vector (item~\ref{itm:bobAcc}), as if the bob were not tied to the rod, using Stormer-Verlet (leapfrog).}
 
 \item{Snap the above hypothetical position to the nearest point of the circle of radius \texttt{L\_rod}
  around the new pivot position (item~\ref{itm:baseVelAndPos}). This keeps the direction from the pivot to the
 predicted position (the new rod angle) and sets the distance to \texttt{L\_rod}.}
 
 \item{Compute the bob's absolute velocity associated with step $k$ as the length of the chord from its position at the end of step $k-1$ to its position at the end of step $k$, divided by $\dt$ (for small $\dt$, this is an
  estimate of the bob's average velocity along the actual curved path during step $k$). \label{itm:bobVel}}
\end{enumerate}

\section{Validating the Model}\label{sec:validating}

We validated our model and calculations as follows. 
We compared the threshold frequencies as predicted by the analytical models 
with the results of our simulations when run in \cmode and in \fmode with a heavy base and a light bob. Table~\ref{tab:ValidationTable} shows that in \cmode, with frequencies just below and just above (using increments of 0.01~Hz) the analytically predicted threshold, the pendulum falls or remains upright, respectively; and the results in \cmode are close to the results in \fmode with a heavy base and a light bob. 

Running the simulations in \cmode, we have also computed the values for various run characteristics as predicted by the analytical (averaged) ODE calculations and produced alerts and optionally stopped the simulation when deviations were above 15\%. This threshold was chosen to balance the handling of cumulative numerical errors, averaging effects in the analytical calculations, and the effects of choices of $\dt$ and duration of history retention for analysis and graphing on simulation run time. The observed deviations remained below the threshold.  

\begin{table}[t] 
    \noindent\hspace*{-1.5cm}
  	\includegraphics[scale=0.7,trim={0 450 100 050},clip]{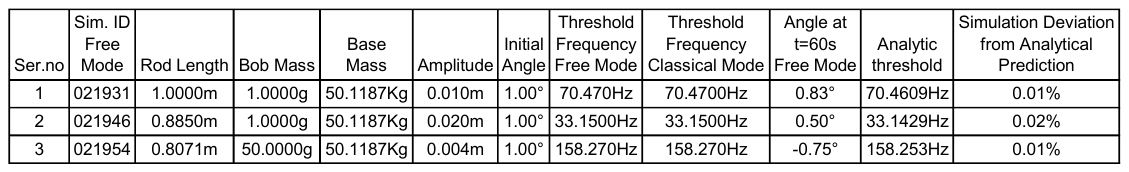}
   
	\caption{Comparing Analytical results with simulation. 
    The analytical formula sets the threshold frequency at $\frac{\sqrt{2gL}}{2\pi A}$; 
    The simulations' threshold frequency is the first one, in increments of 0.01~Hz in which the angle of the pendulum remains less than \ninetydeg  for 120~seconds. 
    }   
  
    \xv 
  \hrule
	\label{tab:ValidationTable}
	
\end{table}
\section{Results}\label{sec:results}

Tables~\ref{tab:ExperimentTable} and~\ref{tab:TimeToFallByBaseMass} show selected simulation results. As stated earlier, we defer for future research a more detailed characterization of the relations between various configuration parameters and the pendulum behavior in the extended model.  

The main results in the present paper are as follows. 

\xn First, in \fmode,  the mass of the base affects the behavior of the pendulum.  Specifically, for a given amplitude, rod length and bob mass, within the tested ranges of base mass, the higher the base mass, the lower the threshold frequency (see, for example, in Table~\ref{tab:ExperimentTable} simulation IDs 111846 vs. 111902 or 112123 vs. 112051). 

Second, for a given frequency below the threshold one, with fixed bob mass, rod length and amplitude,  the higher the base mass, the longer it takes the pendulum angle to reach \ninetydeg (see, for example, in Table~\ref{tab:TimeToFallByBaseMass}, the three groups of results in rows 1-4, 5-9, and 10-13, for fixed frequencies of 70, 28, and 31.6~Hz.)

Third, as shown in Table~\ref{tab:ExperimentTable}, third column from the right, the base, and with it the entire device, always moves. When the base mass is small relative to the bob mass, or when operating at high frequencies, the device's displacement, velocity and acceleration may even overshadow the significance of the behavior of pendulum attached to the base.

\begin{figure}[h] 
    \noindent\hspace*{-2cm}
  	\includegraphics[scale=0.83,trim={45 600 0 50},clip]{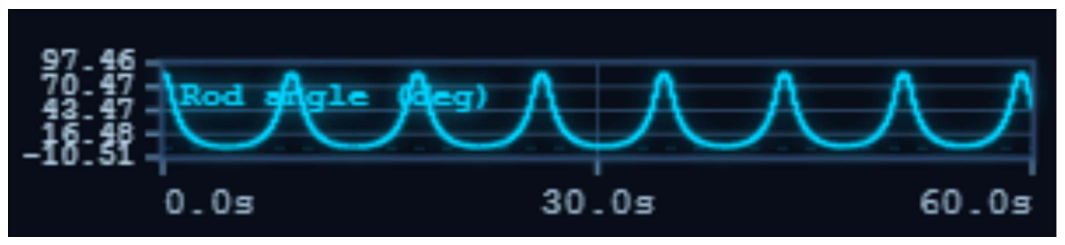} 
    \captionsetup{width=\textwidth}
	\caption{Wide rod-angle oscillation that do not cross the vertical. Results from Simulation ID 141042. 
    The rod angle fluctuates between $1.95^\circ$ and $85^\circ$ seven times in 60 seconds.
    }   
  \xv 
  \hrule
	\label{fig:Swing5to85}
	
\end{figure}

Fourth, under certain circumstances, see, e.g., Figure~\ref{fig:Swing5to85}, 
the pendulum exhibits wide low frequency angular swings that do not cross the vertical.  Interestingly, these swings appear to depend on the initial angle. 
Such swings were observed also in some demonstration videos, such as ~\cite{Ludic2014KapitzaVideo}. 

A fifth intriguing phenomenon (not shown here) is that, in addition to (a) the pivot's fast oscillations in its path and (b) the slower oscillations of the rod angle (in many cases, around the vertical), we observe that the range or amplitude of the above angle oscillations also fluctuates, i.e., the magnitude of the swing amplitude keeps shrinking and growing periodically.  
This effect is observed, among others,in the predicted swings of less than \onedeg around the vertical in \cmode.    

We defer analysis of the fourth and fifth  observations, be they well known and/or understood, a novel observation, or an artifact of the numerical simulation. 

\begin{table}[t] 
    \noindent\hspace*{-3cm}
  	\includegraphics[scale=0.86,trim={45 300 0 50},clip]{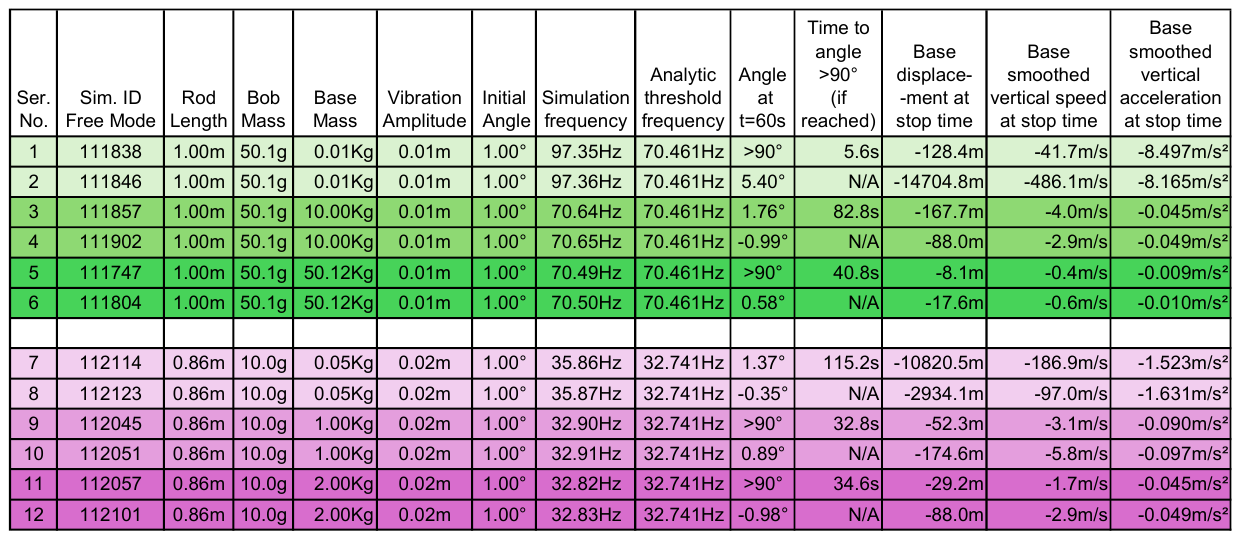} 
    \captionsetup{width=15cm}
	\caption{Simulation results examples: threshold frequencies in \fmode. 
     Same-color pairs of simulations show the highest frequency in which the pendulum angle exceeded~\ninetydeg in less than 120 seconds, and the lowest frequency where it did not (referred to as the \emph{threshold frequency in \fmode}); in frequency increments of 0.01 Hz.  \\ 
    For a given rod length and bob mass, the larger the base mass, the lower threshold frequency in \fmode. Furthermore, the smaller the base mass, the higher the acceleration, velocity and displacement of the base and with it the whole apparatus, reaching a displacement of 14 kilometers in 60 seconds for the simulation in row 2 (due in part to ordinary gravitational effects on the bob, and from it, on the entire device). 
    Note: the increase in angle for frequencies just below the threshold may be slow;  see, e.g., row 3. 
    For additional data and higher precision for the data displayed here see the result files in the supplemental material.
    }   
  
  \hrule
	\label{tab:ExperimentTable}
	
\end{table}

\begin{table}[t] 
  	\includegraphics[scale=0.83,trim={45 300 0 50},clip]{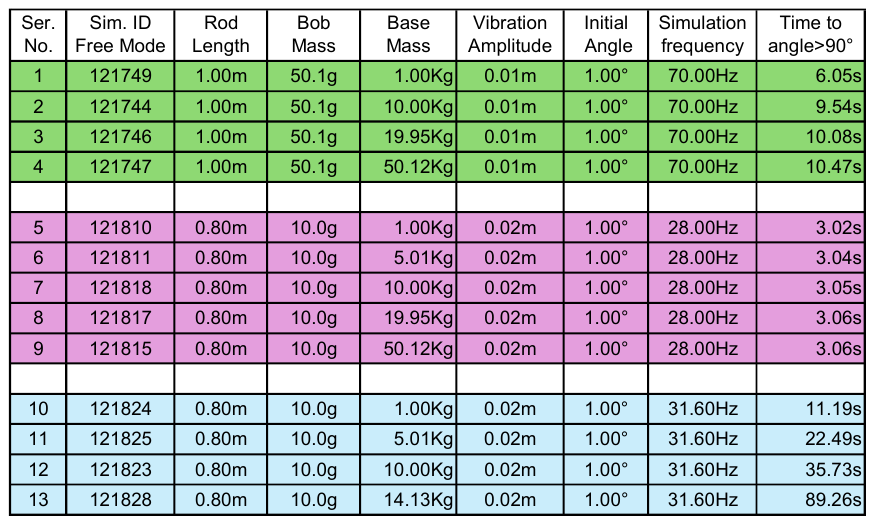} 
    \captionsetup{width=15cm}
	\caption{Results examples: Base-mass effect on time to exceed \ninetydeg in \fmode. 
    Same-color groups of simulations show, in the rightmost column, the increase in that duration (the equal values in rows 8 and 9 are likely  due to our limiting of time unit precisions to 0.01~seconds).  
    }   
  \xv 
  \hrule
	\label{tab:TimeToFallByBaseMass}
	
\end{table}


\section{Conclusion}\label{sec:discussion}

Via a numerical simulation, we have shown that the coupling of the Kapitza Pendulum to a massive Earth and thus fixing the pivot's path in  space plays a major role in facilitating this effect. Specifically, we have shown that the mass of the base to which the apparatus is attached has direct effects on the behavior of the pendulum. 

 More generally, we have shown an example of a system where persistent external processes and environment properties that possess energy and inertia at significantly higher scale than the parameters of the system being studied, and that are largely unaffected by any feedback or reaction from the system, can induce order in internal system processes. 
Indeed, one may map the view of a system and its external environment, to a view of a subsystem operating within a containing system. The terms internal and external are also tentative, as the environment conditions and forces may be manifested deep inside system components while being oblivious to this containment or to their effect on the system. 

One ramification of this broader perspective on sustainment of certain behaviors is that it may bring such behaviors, surprising as they may be at first, into the realm of what is considered intuitive.

While these effects are known in other contexts, such as Paul Trap for suspending a particle in oscillating electromagnetic fields~\cite{paul1990ionTrap}, or bird and insect hovering~\cite{taha2020vibInsectStable}, 
our main research goal in this area is inspired in part by Schroedinger's questions and conjectures in What is Life~\cite{schrodinger1944WhatIslife} concerning how organisms may extract order from their environment. We are interested in generalizing and  formalizing the mechanisms by which certain externally sustained properties may be propagated across subsystems, both in nature and in engineered systems.  

Conversely, it will be interesting to find systems that are counter-intuitively sustained in unstable states, but that do not depend on external processes as described here, and then study the distinctions between the different kinds of sustainment effects.

As mentioned in earlier sections, a separate future research trajectory is to refine the above analysis of the Kapitza Pendulum, and formalize the patterns governing the relations between the various parameters of the apparatus and its behavior. Such studies may include additional operation modes, for example, considering the parameters of coupling to planet Earth, such as a spring constant and/or damping, as well as additional observed properties such as wide periodic pendulum swings that do not cross the vertical.

\xv 
\xv 
\subsection*{Use of AI in this work}

\xv

The authors contributed all the basic ideas underlying this paper.
The AI tools Claude, Claude Code, ChatGPT, Perplexity and Gemini were used in this research and manuscript preparation for: 

\begin{enumerate}
\item 
Assistance in searching for relevant papers and related work, extracting relevant points from accessed papers, and obtaining initial support for the novelty of the paper’s contribution. 
\item Generating  simulation software code and interactively enhancing such code. This was done using detailed specification by the authors which included, among others,  earlier software code versions created by the authors. 
\item Assistance in exploring various approaches for the numerical calculations, comparing integration methods, etc. \item Assistance in phrasing various paragraphs – interactive discussion on various styles and choices of words. 
\end{enumerate}

\xv 
\section*{Acknowledgments}
\xv 
We are grateful to Zvi Artstein, of blessed memory, for many years of friendship and collaboration, and for sharing with us knowledge and insights on the present subject. 
We thank Zvi Grossman for drawing our attention to Artstein's research on the Kapitza Pendulum. 
Our research was supported in part by research grants to DH from Louis J. Lavigne and Nancy Rothman, the Carter Chapman Shreve Family Foundation, Dr. and Mrs. Donald Rivin, and the Estate of Smigel Trust.

\bibliographystyle{apalike} 

\end{document}